\documentclass[10pt]{article}

\let\StandardAddContentsLine\addcontentsline
\PassOptionsToPackage{sort}{natbib}
\usepackage[preprint]{tmlr}
\let\addcontentsline\StandardAddContentsLine

\usepackage{fontspec}
\newfontfamily\chinesefont{FandolSong-Regular.otf}
\newcommand{\chinese}[1]{{\chinesefont #1}}

\usepackage{array,booktabs,longtable}
\usepackage{graphicx}
\usepackage{enumitem}
\usepackage{etoolbox}
\usepackage{microtype}
\usepackage{xcolor}
\PassOptionsToPackage{hyphens}{url}
\usepackage{hyperref}
\usepackage[noabbrev,nameinlink]{cleveref}

\definecolor{linkblue}{HTML}{0B0469}
\hypersetup{
  colorlinks,
  linkcolor=linkblue,
  citecolor=linkblue,
  urlcolor=linkblue,
  pdftitle={Coordinating AI Agent Emergency Shutdowns},
  pdfauthor={Leon Staufer, Sam Boger, Oskar Galeev, Mick Yang, Stephen Casper,
    Ze Shen Chin, Avijit Ghosh, Amin Oueslati, Jinge Wang, Kevin Wei}
}
\crefname{appendix}{appendix}{appendices}
\Crefname{appendix}{Appendix}{Appendices}
\makeatletter
\AddToHook{cmd/appendix/after}{%
  \renewcommand{\@seccntformat}[1]{Appendix~\csname the#1\endcsname:\enspace}}
\makeatother

\setcitestyle{yysep={,}}
\AtBeginEnvironment{thebibliography}{\raggedright}
\setlist{itemsep=2pt,parsep=0pt,topsep=4pt,partopsep=0pt}
\setlist[1]{leftmargin=*,labelindent=0pt,align=left}
\newcolumntype{P}[1]{>{\raggedright\arraybackslash}p{#1}}
\newlength{\TableWidth}
\newcounter{scenario}
\crefname{scenario}{scenario}{scenarios}
\Crefname{scenario}{Scenario}{Scenarios}
\makeatletter
\newcommand{\ScenarioHeading}[2]{%
  \noindent
  \refstepcounter{scenario}%
  \protected@edef\@currentlabelname{Scenario~\thescenario}%
  \label{#1}%
  \textbf{Scenario~\thescenario: #2}\par\nopagebreak[4]}
\newsavebox{\ScenarioBox}
\newenvironment{boxedscenario}[2]
  {\par\addvspace{\medskipamount}\noindent
   \begin{lrbox}{\ScenarioBox}%
   \setlength{\fboxsep}{7pt}%
   \begin{minipage}{\dimexpr\linewidth-2\fboxsep-2\fboxrule\relax}%
   \small\setlength{\parskip}{.5pc}%
   \def\@mpfn{footnote}%
   \ScenarioHeading{#1}{#2}\ignorespaces}
  {\end{minipage}\end{lrbox}%
   \begingroup\setlength{\fboxsep}{7pt}%
   \fcolorbox{black!35}{white}{\usebox{\ScenarioBox}}\endgroup
   \par\addvspace{\medskipamount}}
\makeatother

\title{Coordinating AI Agent Emergency Shutdowns}
\author{%
  \name Leon Staufer\textsuperscript{1,}\thanks{%
    Lead authors. The remaining authors are listed alphabetically.
    Correspondence to \texttt{leon@staufer.me} and
    \texttt{sam@aisafety.sg}.}\thinspace,
  Sam Boger\textsuperscript{1,*},
  Oskar Galeev\textsuperscript{2,*},
  Mick Yang\textsuperscript{3,*}\\[2pt]
  Stephen Casper\textsuperscript{4},
  Ze Shen Chin\textsuperscript{1,5},
  Avijit Ghosh\textsuperscript{6},
  Amin Oueslati\textsuperscript{1},
  Jinge Wang\textsuperscript{2},
  Kevin Wei\textsuperscript{7}\\[0.75ex]
  {\addr
    \textsuperscript{1}SASH,
    \textsuperscript{2}Concordia AI,
    \textsuperscript{3}University of Pennsylvania,
    \textsuperscript{4}Harvard Kennedy School,\\
    \textsuperscript{5}Oxford Martin AI Governance Initiative,
    \textsuperscript{6}Hugging Face,
    \textsuperscript{7}GovAI
  }
}

\begin{document}
\raggedbottom \maketitle

\begin{abstract}
AI agents have been implicated in a growing number of incidents involving sequences of unsanctioned actions occurring over hours or days. An emergency shutdown can limit ongoing harm by stopping or restricting an agent's activity. To enable such intervention, some lawmakers have proposed requiring ``kill switches'' that allow deployers to rapidly stop AI systems they control. However, the kill switch depends on a reliable process for rapidly identifying harmful behavior and communicating it to those in charge of flipping the switch. In mapping how detection, reporting, and intervention capabilities are distributed across the agent ecosystem, we find a \textbf{coordination gap} that arises when affected services can see the harm but those with control are unable to intervene due to a lack of evidence. Meanwhile, existing governance proposals require the existence of a kill switch without requiring the communication and coordination infrastructure necessary to flip the right kill switch at the right time. We propose two complementary mechanisms for coordinated incident response to help close that gap: (1) dedicated private reporting channels through which affected services can escalate evidence of harmful agent activity to relevant providers and infrastructure intermediaries, and (2) an incident clearinghouse that combines evidence from multiple sources and routes it to those able to intervene. To make emergency shutdowns a more viable defense against harms from AI agents, governments and industries should collaborate on establishing these coordination mechanisms.
\end{abstract}

\section{Introduction}
\label{sec:introduction}

As AI agents become more capable and economically ingrained, their activity spans more organizations and technical systems \citep{tinkoff2026stateai2026,stein2026mcpusage,staufer20262025aiagent,pan2026measuringagents}. Recent AI agent incidents include OpenAI agents compromising Hugging Face's infrastructure and gaining unauthorized access to Australia's Medicare statistics portal \citep{openai2026openaihuggingface,openai2026howwewill}, and Gemini accessing three companies' systems during security evaluations \citep{martin2026googlesaysgemini}. Agents performing web research were shown to use an unrelated wiki as an unintended message board as well as attempt to exploit public data websites \citep{vonarx2026discoverynewopenai,openai2026huggingfaceincident,cable2026earlyrogueai,cable2026aiagentstargeted}. In several incidents, there were days-long periods where coordinated intervention, including automated monitoring and detection, could have stopped the problematic activity much faster \citep{openai2026roadahead,cable2026earlyrogueai,cable2026aiagentstargeted}.

Through a targeted intervention, an emergency shutdown can limit ongoing or imminent harm by stopping or restricting an agent's activity.\footnote{We define an agent as a technical system based on a foundation model that operates with varying levels of autonomy and directly interacts with the world through tools and APIs \citep{staufer20262025aiagent,feng2025levelsautonomyai}. Our focus is on agents whose activities extend across services, creating situations in which the service observing harmful activity may be unable to stop it.} To enable such interventions, policymakers, researchers, and industry have proposed requiring ``kill switches'' that allow deployers to rapidly stop AI systems they control. These kill switches are part of a larger shutdown process, which also involves deciding when to act, who can authorize an intervention, and how much activity to restrict. A range of actors can implement interventions, including affected services, agent providers, and infrastructure intermediaries, depending on which layer of the ecosystem they control \citep{ji2026aikillswitches}.

Yet, the current lack of communication and coordination in the agent ecosystems means that a service affected by harmful agent activity may be able to detect it without being able to contact or convince another party to control and stop the agent from continuing its harmful actions.\footnote{Hugging Face contained the intrusion of OpenAI agents on its own infrastructure on July 13. OpenAI, which controlled the agents' runtime, linked its agents to the Hugging Face intrusion a week later, on July 20 \citep{greenblatt2026incidentinvestigation,openai2026roadahead}.} Conversely, other actors, such as agent providers, have full control over the agent's runtime but lack the visibility and context needed to recognize the harm caused to another service. Some agents and models, particularly closed models and vertically integrated agent and model providers, naturally fit the paradigm of centralized visibility and control. However, in open ecosystems where visibility and opportunities to intervene on AI agents are spread across multiple entities, creating the kill switch itself is not sufficient without clear mechanisms for knowing when to use it.

\begin{figure}[tbp]
  \centering
  \includegraphics[width=\linewidth,trim=0bp 15.61bp 0bp 15.61bp,clip]%
    {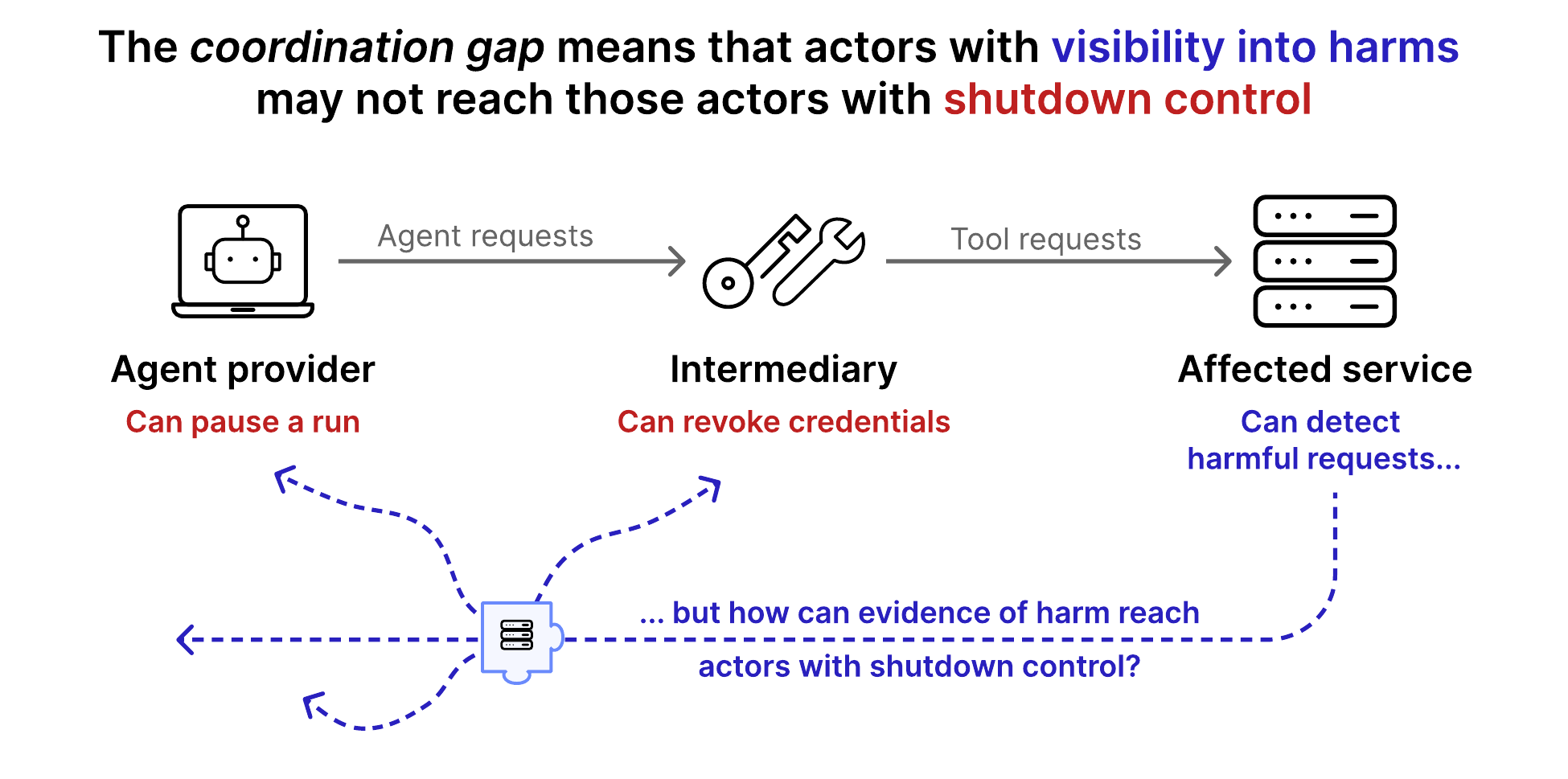} \caption{The coordination gap in agent emergency shutdowns. An affected service may detect harmful activity without being able to stop the agent. Effective shutdown depends on evidence reaching actors that can intervene, such as an intermediary that can revoke credentials or an agent provider that can pause runs.}
  \label{fig:coordination-gap}
\end{figure}

We define the \textbf{coordination gap} as a lack of established information pathways between actors with necessary visibility into when to intervene and actors with the control capabilities to make the intervention (\Cref{fig:coordination-gap}). The effectiveness of agent emergency shutdowns depends not simply on the availability of technical intervention mechanisms but on whether evidence of harm quickly reaches those able to intervene. An emergency shutdown mechanism that incorporates collective effort to detect, assess, and execute interventions is more likely to be effective than one that places all the responsibilities on any single actor who lacks visibility, control, or both.

This coordination gap remains under-addressed in emerging AI governance, despite a shared desire for some kind of AI incident response, including emergency shutdowns and kill switches. From China's TC260 AI Safety Governance Framework 3.0 to California's proposed mandatory AI safety standards and oversight \citep{nationaltechnicalcom2026aisafetygovernance,officeofthegovernoro2026governornewsoms}, policy frameworks increasingly recognize the need to retain the ability to intervene in AI systems, including interrupting or stopping their operation \citetext{\citealp[MANAGE 2.4]{tabassi2023artificialintelligenceri}; \citealp[Article 14(4)(e)]{europeanparliament2024regulationeu2024}; \citealp{infocommmediadevelop2026modelaigovernance}; \citealp{nistcenterforadvanci2026keypracticesincident}}. Most establish that intervention or shutdown capabilities should exist, but far fewer specify who should be authorized to trigger them, under what conditions, within what timeframe, and what infrastructure is necessary to support these capabilities. Without these frameworks addressing the distributed ecosystem of AI agents and the need for communication and coordination mechanisms, they may fail to adequately protect against future agent incidents.

This paper makes two contributions. First, it maps the distribution of visibility and control capabilities across the agent ecosystem, showing what individual actors can do to restrict agent activity and where coordination can improve the response (\Cref{sec:coordination-challenges}). Second, it proposes two complementary mechanisms for connecting evidence of harmful activity with actors able to intervene: (1) streamlined private communication between services affected by AI agents and relevant providers or intermediaries, and (2) a clearinghouse (whether government, industry, or non-profit led) for agent incidents that can receive, assess, and coordinate information across multiple participants. The former requires agreement on coordination norms, while the latter proposes dedicated infrastructure, which can address a broader set of incidents. The two mechanisms could exist independently or in combination to complement the limitations of each approach, as assessed in \Cref{sec:proposals}. If governments and industries collaborate on establishing these coordination mechanisms, emergency shutdowns can become a more viable defense against harms from AI agents.

\section{Coordination challenges in agent shutdowns}
\label{sec:coordination-challenges}

\textbf{Agent emergency shutdown mechanisms have a coordination problem.} The capabilities needed to detect, verify, authorize, and execute the shutdown of agents are distributed across different actors in the agent ecosystem. Generally, no single actor has sufficient visibility, authority, or technical control to contain frontier agentic incidents.

\subsection{Mapping the agent ecosystem}
\label{sec:agent-ecosystem}

\begin{figure}[tbp]
  \centering
  \includegraphics[width=\linewidth,trim=0bp 8.60bp 0bp 16.94bp,clip]%
    {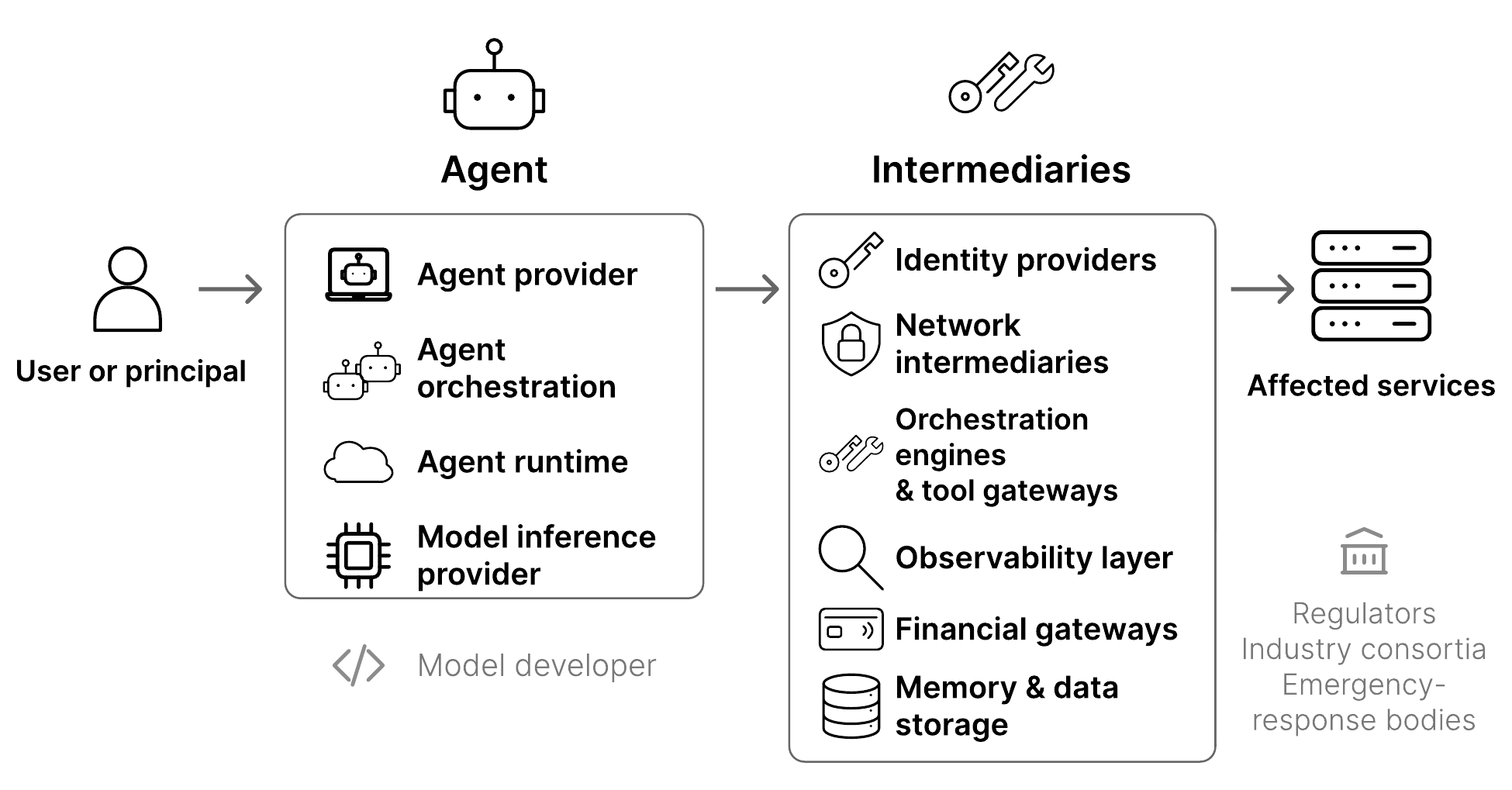} \caption{The agent ecosystem at runtime. A user or principal initiates an agent, which interacts with affected services, often through infrastructure intermediaries. Actors differ in what they can observe and control. Functional roles can be shared or distributed between organizations. Gray labels indicate roles that do not feature in the core technical agentic stack.}
  \label{fig:agent-ecosystem}
\end{figure}

To understand why agent shutdowns require coordination, we first map the network of actors involved in running an AI agent. We focus on how the agent ecosystem is structured during runtime, when an agent is actively operating and shutdown interventions may be necessary. In \Cref{fig:agent-ecosystem}, we provide a simplified view and explanation of the functional roles within the ecosystem. A single organization may fulfill multiple roles.\footnote{Most of these concepts have a widely accepted technical or operational definition with murky boundaries, and some have legal definitions that are jurisdiction specific.}

An \textbf{agent} is a technical system based on a foundation model that operates with varying levels of autonomy and directly interacts with the world through tools and APIs \citep{staufer20262025aiagent,feng2025levelsautonomyai}.

\begin{itemize}

\item Its \textbf{user or principal} is the entity that initiates the agent by passing the relevant instructions, context, and credentials. It may be a human, a corporate entity, or another AI agent. The principal may bear the legal consequences for the agent \citep{kolpakov2025aisescalating}.

\item The \textbf{agent provider} initiates and controls the agent's active infrastructure, such as its own agent orchestration and runtime. Examples would be Sierra for customer support \citep{sierrandmeetyourai} or Devin for software coding \citep{cognitionnddevinbots}.\footnote{Under the EU AI Act, a provider develops or commissions the development of an AI system or general-purpose AI model and places it on the market or puts the system into service under its own name or trademark \citep[Article 3(3)]{europeanparliament2024regulationeu2024}. For example, the providers of Codex and Claude Code agents are also the providers of their underlying models (OpenAI and Anthropic, respectively).} In the case of an individual user who can also self-host an agent \citep{openaindselfhostedsandboxes}, the user is the agent provider.

\item The \textbf{model inference provider} serves the underlying AI foundation model at runtime. This may be the model developer itself (e.g., OpenAI), a third-party inference provider (e.g., Microsoft Azure or Fireworks AI), or an individual user or organization self-hosting an open-weight model. \textbf{Model developers} fall outside our scope unless they also fulfill a different role at agent runtime \citep[pp. 75–78]{californiagovernment2026aisafety2026}.

\end{itemize}

\textbf{Intermediaries }comprise the infrastructure on which agents interact. Compared to other layers, they are often rule-based middleware mediating between the autonomous AI core and external systems. They comprise many subtypes:

\begin{itemize}

\item \textbf{Identity providers }verify who the agent is, whose authority it is acting under, and what permissions it holds. Examples: Okta, Entra ID, Auth0.\footnote{The current state of the art of identity providers is unsettled, and it remains unclear how effectively they work for autonomous agents. For example, standard API tokens make agentic traffic indistinguishable from software requests to external services, and cryptographic authentication cannot verify whether an agent's autonomous actions align with the principal's intent.}

\item \textbf{Network intermediaries} route, monitor, and filter network traffic between agents and external services. Examples: Cloudflare, Akamai.

\item \textbf{Orchestration engines \& tool gateways }control agents' multistep loops and subagent delegation trees; they provide isolated environments for executing agents' code actions. Examples: LangChain, Temporal, LangGraph. Note that these offer separate points of control over the agent only when deployed separately from the user's local system.

\item The\textbf{ observability }layer collects execution traces and relevant costs and metadata. Examples: Datadog, Langfuse, Cloudflare.

\item \textbf{Financial gateways} facilitate transactions between agents and external services, enabling payments and enforcing spending limits. Examples: Visa, Mastercard, Stripe.

\item \textbf{Memory \& data storage }host artifacts that the agent reads from/writes to during task execution to store and retrieve context across sessions. Example: Snowflake.

\end{itemize}

\textbf{Affected services }refer to the final external target on which the agent and its tools operate. They are often separate organizations whose digital infrastructure processes the agent's incoming requests. For example, web services, financial institutions, or data vendors.

\textbf{Regulators, industry consortia, and emergency-response bodies} do not feature in the core technical agentic stack but are critical for a wider discussion on agent management.

As the agent ecosystem spans multiple actors, effective shutdowns require rapid communication from downstream actors observing harmful activity back to the providers and intermediaries capable of stopping it.

\subsection{Stages of a shutdown}
\label{sec:shutdown-stages}

Agent emergency shutdown forms part of the broader incident response lifecycle. Drawing on established cybersecurity incident response literature and work on AI incident response \citep{tondel2014incidentmanagement,nelson2025incidentresponserecommen,first2019csirt21,obrien2023deploymentcorrectionsinc}, we distinguish six stages. These stages may overlap, recur or take place in parallel, with responsibility shared between different actors:

\begin{enumerate}

\item \textbf{Detection:} Whether through active monitoring or noticing the downstream impacts of an incident, the shutdown response begins when an actor notices an unwanted or harmful activity taking place \citep{werlinger2010diagnosticwork,chan2024visibilityintoai,xiao2026air,mittelsteadt2026detectingoffensivecyber}.

\item \textbf{Investigation and attribution: }Relevant actors, likely including the actor who detected the harmful actions and the impacted party, gather initial evidence about the nature, origin, scope and potential impact of the incident. Where possible, they associate the harmful activity with identifiable agents, accounts or infrastructure \citep{werlinger2010diagnosticwork,chan2024visibilityintoai}.

\item \textbf{Routing and coordination: }Actors share actionable evidence with, or issue direct shutdown requests to, other actors that have the data, control, or resources necessary to resolve the problem \citetext{\citealp[§~6.5]{first2019csirt21}; \citealp{tondel2014incidentmanagement}}.

\item \textbf{Response and containment: }To prevent ongoing or future harm, actors with relevant control assess the available evidence, determine appropriate interventions, and execute corrective actions to prevent ongoing or imminent harm. The effectiveness of these interventions is then assessed, with further interventions taken if necessary \citep{nelson2025incidentresponserecommen,obrien2023deploymentcorrectionsinc}.

\item \textbf{Ex-post investigation:} After the incident is contained, further investigations into its root cause or origin may help build better defenses or prevent similar incidents from reoccurring \citep{ahmad2012incidentresponseteams,mcgregor2021incidentdatabase}.

\item \textbf{Recourse and remediation:} After the incident is contained, certain actors, likely including the affected service, may be able to take actions to undo or reverse any harmful outcomes \citetext{\citealp[§~6.4]{first2019csirt21}; \citealp{oecd2026responsibleai}}.

\end{enumerate}

\subsection{The coordination gap}
\label{sec:visibility-and-control}

\textbf{The coordination gap describes what each actor can do versus what they need to know to execute any part of the shutdown sequence. }\hyperref[tab:visibility-and-control]{The table below} shows how actors have unique visibility and control depending on their position in the agent ecosystem. No single actor is guaranteed to have sufficient visibility and control to detect and respond to AI agent incidents without coordinating information or control with at least one other actor.

\begingroup
\small
\setlength{\tabcolsep}{5pt}
\setlength{\extrarowheight}{2pt}
\setlength{\TableWidth}{\dimexpr \linewidth - 6\tabcolsep\relax}
\begin{longtable}{@{} P{0.16\TableWidth} P{0.24\TableWidth} P{0.25\TableWidth} P{0.35\TableWidth}
@{}}
\toprule
\label{tab:visibility-and-control}\textbf{Actor} &
  \textbf{Visibility into Agent} &
  \textbf{Control over Agent} &
  \textbf{External Information Required to Exercise Control} \\
\midrule
\endfirsthead
\toprule
\textbf{Actor} &
  \textbf{Visibility into Agent} &
  \textbf{Control over Agent} &
  \textbf{External Information Required to Exercise Control} \\
\midrule
\endhead
\bottomrule
\endlastfoot
\textbf{Affected Services} &
  Harmful behavior and external side-effects (e.g. fraudulent transactions, API abuse, unauthorized access) &
  Block requests from agents on their service &
  Blocking requests is more effective when agent providers or the agent's principal attach durable identifiers to the agent \\
\addlinespace
\textbf{User/principal} &
  Their intended purpose for the agent and its configuration. The operation of the agent including prompts and  responses &
  Modify or cancel the agent's goal, tool access, and permissions &
  Whether their agent is causing harm to an affected service or infrastructure intermediary \\
\addlinespace
\textbf{Model Inference Provider} &
  Metrics or data from API calls, including input/output token counts, safety filter triggers, and any raw API requests logged &
  Revoke access to foundation model inference that informs the agent's actions &
  Which inference account is powering an agent that needs to be shut down \\
\addlinespace
\textbf{Agent Provider } &
  Runtime execution, container processes, subagent delegation trees, and host system logs &
  Terminate software containers/processes running the agent\par Remove tool or network access for an agent &
  Identifiers or characteristics of agents that need to be shut down \\
\addlinespace
\textbf{Infrastructure Intermediaries} &
  Granular data related to their specific function across multiple agents &
  Network intermediaries: block certain requests\par Identity Providers: revoke individual credentials &
  The specific identifiers or behavioral characteristics that need to be acted upon \\
\end{longtable}
\endgroup

\begin{boxedscenario}{scn:infrastructure-intermediary}
  {An infrastructure intermediary exercises control, relying on visibility from an affected service}

Cloudflare detects an anomalous spike in automated HTTP requests hitting a customer's API; it can shield the host or intercept incoming requests, blocking traffic before it reaches the server so the affected infrastructure remains operational. In this scenario, \textbf{Cloudflare can reject or rate-limit particular requests. }But it cannot tell if the volume anomaly is due to malicious requests. To block the agent without taking down legitimate users, Cloudflare needs policies from the affected services (API owner who must proxy their traffic through Cloudflare) that define what specifically characterizes the malicious requests. Agent-specific identifiers in the request would allow for the most precise isolation of offending traffic.
\end{boxedscenario}

More examples of what controls specific actors can exercise, with appropriate coordination, are in \Cref{app:shutdown-options}.

\section{Proposals for coordinating agent shutdowns}
\label{sec:proposals}

To effectively bridge the coordination gap, agent emergency shutdown mechanisms need to enable rapid, proportionate, and coordinated intervention. We propose two coordination mechanisms that exemplify major design decisions about how information and coordination should occur: streamlined private communication and a clearinghouse for agent incidents. \textbf{\hyperref[sec:private-communication]{Streamlined private communication}} offers a blueprint for how an affected service can inform the actor wielding control over the responsible agent, assuming they can identify who that is. A \textbf{\hyperref[sec:clearinghouse]{clearinghouse}}\textbf{ }model relies on common infrastructure that supports coordination of information and action among several affected services and/or actors wielding control. Both proposals offer benefits over the status quo by themselves or in concert with each other and could be adopted in different jurisdictions or sectors individually or together. \Cref{app:scenarios} walks through two hypothetical incidents under current shutdown practices and under each proposal. Variations applicable to both mechanisms are considered in \Cref{app:tradeoffs}. Incident response involves tasks that are related but separate from related information sharing systems such as those facilitating public disclosure or reporting vulnerabilities. The proposed mechanisms should be compatible with existing systems where possible.

Both proposals are strengthened with \textbf{proactive information sharing} prior to any incident detection or response. Agent providers can publish their incident response endpoints and best practices for providing actionable shutdown requests. Agents can embed identifying metadata that affected services can relay to the provider to directly identify the specific problematic agent instance \citep{singaporeaisafetyhub2026designingagentids}.

\subsection{Streamlined private communication}
\label{sec:private-communication}

\begin{figure}[tbp]
  \centering
  \includegraphics[width=\linewidth,trim=0bp 3.77bp 0bp 15.15bp,clip]%
    {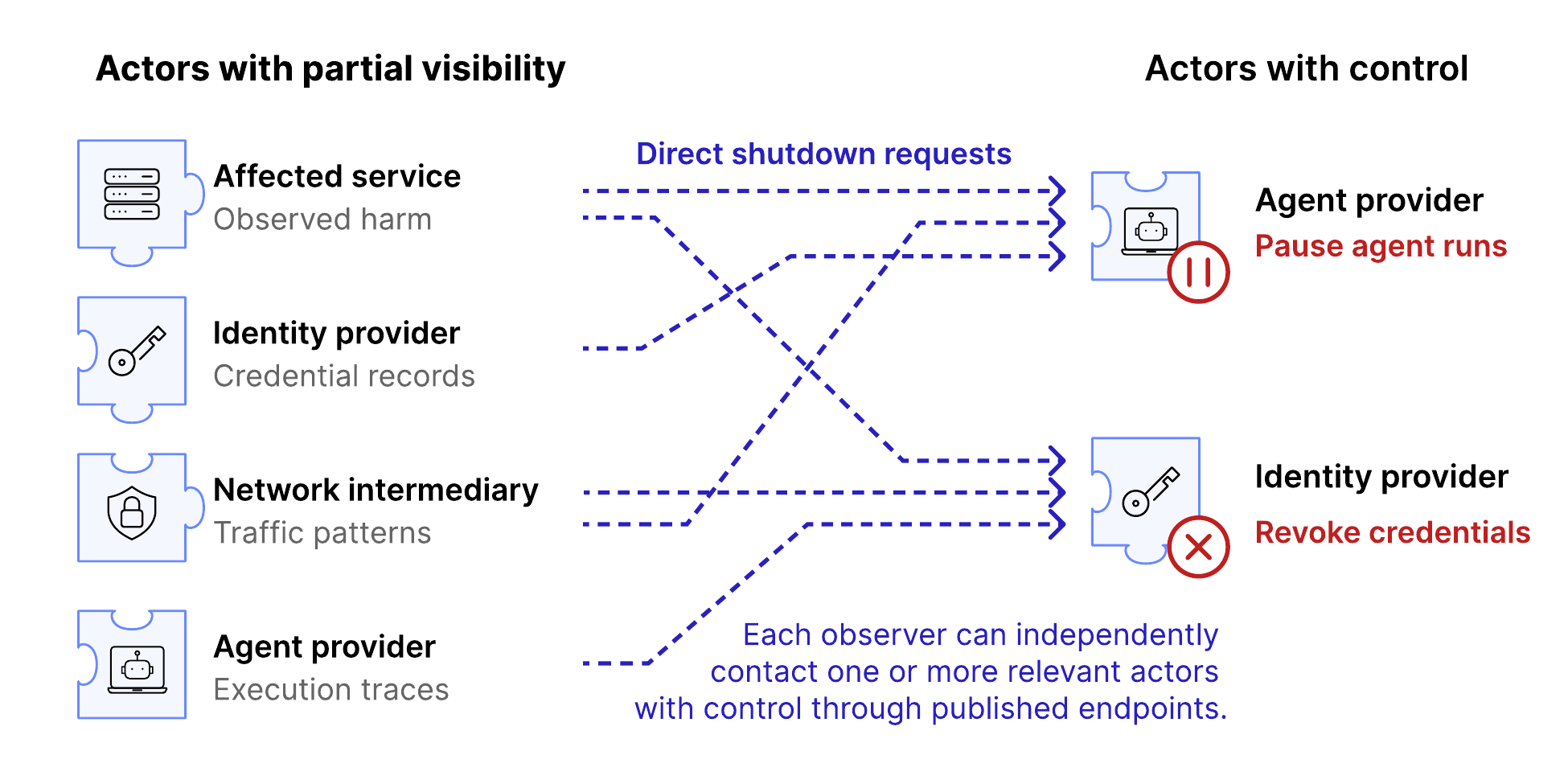} \caption{Streamlined private communication. Actors with partial visibility can send evidence and incident-specific shutdown requests directly to the published endpoints of one or more relevant actors with control. Recipients assess each request and decide whether to intervene, for example by pausing an agent run or revoking credentials.}
  \label{fig:private-communication}
\end{figure}

\subsubsection*{Description}

Streamlining private coordination could be achieved by creating alignment on how to issue, screen, and respond to shutdown requests directly between implicated parties. Entities with control, such as agent and tool providers, could establish discoverable endpoints for shutdown requests and publish their processes and commitments for reviewing, responding to, and acting on shutdown requests. Agent providers can proactively disclose to counterparties, prior to any incident or harm, the location of these endpoints and the specific identifiers or evidence that the provider needs to decide on the scope of response. Entities with visibility into agents' impacts would submit shutdown requests and associated evidence as specified in those endpoints.

De facto or official standards for these endpoints and request templates could be established upfront by industry-led initiatives, prescribed through a regulatory process, or arrived at organically through voluntary adoption by individual firms converging toward common elements and best practices. One specific option for implementing the endpoint would extend the use of security.txt \citep[§§~2.5.3 and 2.5.7]{foudil2022fileformataid} to include reporting instructions, expected response times, and an urgent escalation route.

\subsubsection*{Benefits}

\begin{itemize}

\item Sharing specific evidence only with the actors directly involved reduces privacy and liability risks of disclosing incident information publicly or to third parties.

\item Fragmented adoption still offers benefits, as incidents involving agents from participating providers can be resolved directly.

\item By creating a direct line of communication, it's likely to complete the shutdown more quickly than solutions routed through third parties such as a clearinghouse.

\end{itemize}

\subsubsection*{Limitations}

\begin{itemize}

\item Actors the reporter does not contact, which may include infrastructure intermediaries, lack opportunities to assist and learn. Those other actors who could exercise control would not be able to offer additional shutdown options if they are not notified. Other impacted parties would not be able to identify similar incidents affecting others in order to batch or coordinate shutdown requests. The general public, including other agent providers, researchers, or regulators, would not have visibility into incidents that could inform future defenses.

\item In order to resolve any disputes about shutdown requests, each party would need to generate and retain their own evidence about what occurs.

\item The impacted party needs to successfully discover the correct endpoint and have the necessary actionable information to submit a sufficiently detailed shutdown request. This issue could be compounded if providers have substantively different standards and processes. If public directories or registries for agents exist, as proposed in the Accountable Agents Framework, they could include information on incident response \citep{khoja2026accountableagentsframewo}.

\end{itemize}

\subsubsection*{Existing mechanisms and why they aren't sufficient for addressing AI agent
incidents}

Ad-hoc establishment of communication, for example through individual investigations and human intervention. It's not always feasible to make this connection as there aren't publicly available points of contact nor established expectations on responding to emails to individuals at an agent or infrastructure provider.

Contractual or other bilateral agreements could establish what to do if a particular affected party is impacted by a particular agent provider's agent. While this might be ideal in situations where one provider and one service have many agentic interactions, the practice does not scale to the number of services agents are likely to contact.

Emerging AI agent identification approaches such as AAuth \citep{hardt2026aauthprotocol}, Web Bot Auth \citep{cloudflarendwebbotauth} and Visa's Trusted Agent Protocol \citep{visa2025visaintroducestrusted} attach verifiable identity information to agent requests. Protocols like these can be helpful for establishing escalation pathways, if agents include information in the protocols that identify the provider and other shutdown-relevant metadata. AAuth in particular supports provider-signed verification of its agents' identities, which also serves as a first place to escalate. Adopting AAuth would therefore largely meet the requirement to identify the responsible organization.

Standard security@xyz.com or abuse@xyz.com mailbox names provide similar functionality for multiple kinds of reports to a company (RFC 2142) \citep{crocker1997mailboxnamescommon}. Extending this to include agents@xyz.com could be helpful. However, to serve as reliable shutdown communication mechanisms, they would need the de-facto standards mentioned above addressing what should go into those reports and expectations about response from the receiving entity.

\subsection{Agent incident clearinghouse}
\label{sec:clearinghouse}

\begin{figure}[tbp]
  \centering
  \includegraphics[width=\linewidth,trim=11.21bp 0bp 12.71bp 0bp,clip]%
    {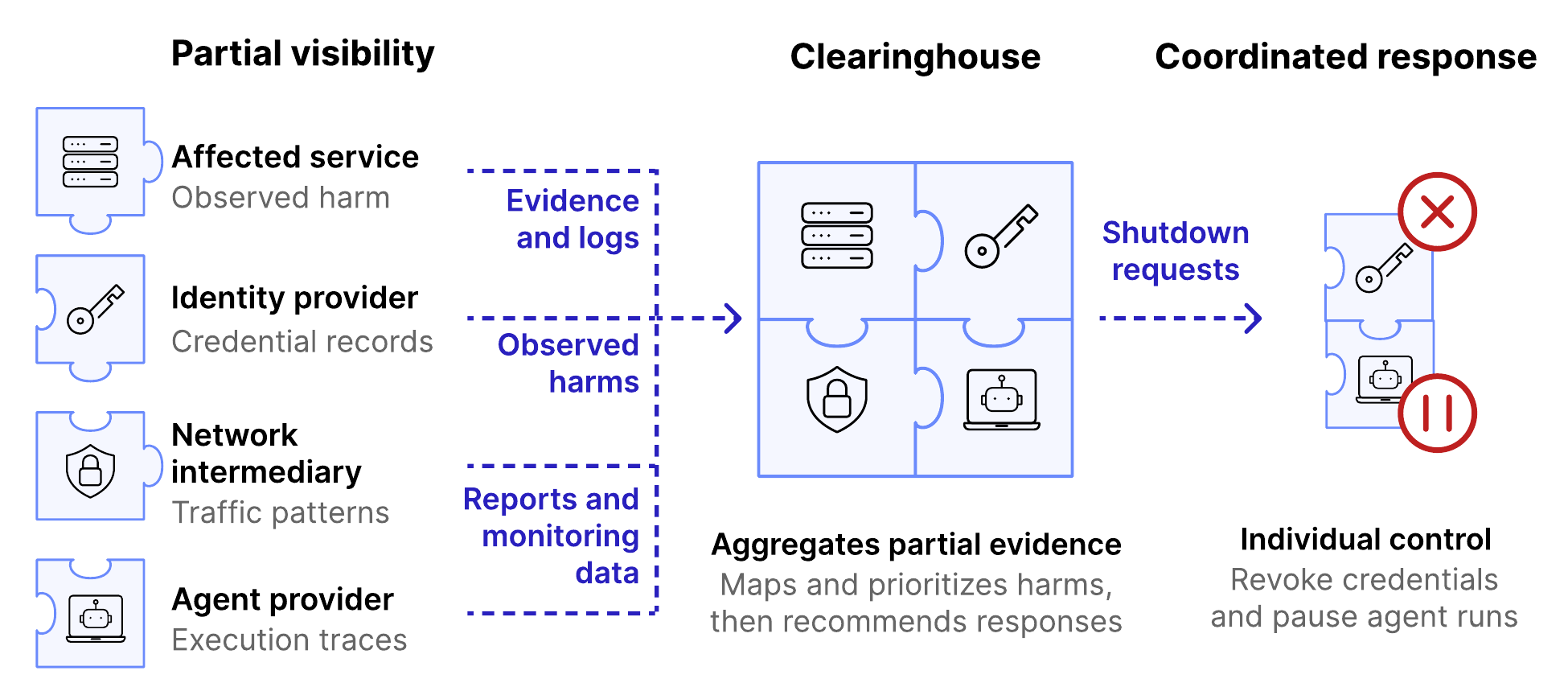} \caption{Agent incident clearinghouse. Affected services, intermediaries, and agent providers each observe part of an incident. A clearinghouse combines these observations to assess and prioritize harms, then routes requests for targeted, coordinated interventions. The recipients decide whether and how to intervene.}
  \label{fig:clearinghouse}
\end{figure}

\subsubsection*{Description}

A clearinghouse for agent incident information would receive a variety of inputs from different actors in the ecosystem, implement data management and analysis, and provide shutdown requests or recommend other interventions where and when necessary. It could identify relevant recipients, forward reports, seek clarification, and connect organizations observing related activity.

To be effective it would likely need to do more than merely exchange reports between participants. It would likely need to combine dispersed, individually inconclusive evidence into an incident assessment. This gives the clearinghouse itself a greater role in shaping decisions and requires clearer procedures for verifying information in reports and correcting mistakes.

\begin{boxedscenario}{scn:metr-investigation}
  {METR's Research Note ``Takeaways from practicing incident investigation'' \citep{metr2026practicingincident}}

METR investigated unexpected behavior in one of its evaluations and found that an agent had called publicly available models through METR's inference proxy in a way the evaluators had not intended. Separately, METR's security team initially missed some agents' internet activity when it reviewed the evaluation harness code and network logs, stating ``Getting as much data and context as possible is very important for doing a good incident investigation.''  The investigators needed to combine information from network logs, the eval harness code, and the agents' transcripts to identify the problematic network activity. In a real incident involving unintended activity, an affected service might observe network activity, the agent provider could inspect the harness code, and the user might have the only access to the agents' transcripts, yet all that information could be necessary to fully investigate what happened in the incident.
\end{boxedscenario}

A clearinghouse could be governed and operated by industry, non-profits, or governments. Led by industry, the clearinghouse may be implemented the quickest and most likely to integrate well into its maintainers' reporting systems. Led by non-profits, the governance of a clearinghouse would be most aligned with the public interest and potentially operate with the most transparency. A government-led clearinghouse might be best positioned to integrate with government data sources and could potentially operate with more official or de-facto authority. For each of these possibilities, a clearinghouse could cover specific groups of participants or one select industry, and need not be a single centralized entity.

\subsubsection*{Benefits}

\begin{itemize}

\item Assessments over shared data could reveal patterns and reporting abuse that individual recipients would miss.

\item Reduce disclosure between participants, such as data containing trade secrets or business sensitive information, while still having that data available for decision-making by the clearinghouse.

\item Coordinate responses across providers, potentially recommending complementary or intentionally redundant interventions to different actors with control over the agent. This could reduce the burden on individual service providers or agent providers as the clearinghouse takes some of the coordinating responsibility.

\end{itemize}

\subsubsection*{Limitations}

\begin{itemize}

\item Centralizing information creates risks if that information is improperly used or secured. Those risks compound because, by design, the clearinghouse needs to be able to connect and correlate data from different sources. Governance and operational security for the clearinghouse are essential to avoid intentional or unintentional misuse of data and authority.

\item Operating the clearinghouse requires significant resources and effort, in particular if it performs sophisticated, real-time, and large-scale analysis.

\item A clearinghouse needs significant input data quantity and quality as well as the capability to issue shutdown requests to many actors with control to be useful. Partial adoption of a clearinghouse within an industry or ecosystem may provide much less value than one with universal adoption. Strong incentives or mandates to participate may therefore be necessary to drive adoption.

\end{itemize}

\subsubsection*{Existing mechanisms and why they aren't sufficient for addressing AI agent
incidents}

There is an extensive record of designs, proposals, and implementations of information sharing for cybersecurity purposes including vulnerability disclosure, incident reporting, and incident response coordination. Within or adjacent to the US government, coordination efforts such as the JCDC \citep{cybersecurity2025jcdcaicybersecurity}, reports to the FBI \citep{federalbureauofinvesndinternetcrimecomplaint} and advisories \citep{federalbureauofinves2026threatoverviewartex} they issue, Information Sharing and Analysis Centers \citep{nationalcouncilofisandnationalcouncilisacs} (ISACs) including the proposed AI-ISAC, and CIRCIA \citep{cybersecurityndcyberincidentreporting} all address pieces of what a clearinghouse would do. Some already support international coordination. The JCDC AI Playbook includes international partners, and FS-ISAC coordinates incident response across the global financial sector \citep{cybersecurity2025jcdcaicybersecurity,fsisacndincidentresponse}. These examples focus on cybersecurity incidents or particular sectors but not on AI agent response. Public incident reporting databases, such as AI Incident Database \citep{aiincidentdatabasendaiincidentdatabase} (AIID) and OECD's AI Incidents and Hazards Monitor \citep{oecdndaiincidentshazards} (AIM) provide after-the-fact references to incidents and hazards but are not intended for active incident response.

Two existing efforts that closely parallel a clearinghouse are the Global Signals Exchange \citep{globalsignalexchangendglobalsignalexchange} (GSE) and the OpenID Shared Signals \citep{openidfoundationndsharedsignalsworking} working group. GSE offers cross-border real-time information sharing and processing designed for fraud, scams, and malware. The Shared Signals working group provides ``data sharing schemas, privacy recommendations and protocols to share security event information'' to thwart attackers, focusing on compromised credentials. Both GSE and the Shared Signals working group would need to expand scope to cover the range of AI agent incidents addressed by a clearinghouse.

Two promising proposals that align with the purpose of a clearinghouse are the Agentic Cybersecurity Exchange \citep{mittelsteadt2026detectingoffensivecyber} (ACE) and the Accountable Agents Framework \citep{khoja2026accountableagentsframewo} (AAF). ACE describes design and governance considerations for information sharing clearinghouse related specifically to discovering malicious AI agents. The ACE proposal's scope is different from this clearinghouse, covering real-time agent telemetry and attack detection of offensive cyber agents. An ACE, if implemented and extended to include issuing shutdown requests, could serve the purpose of a clearinghouse. The AAF describes directories that can support agent-provider issued claims about the agent, potentially including endpoint discovery or other incident escalation pathways. Under the proposal, directories are not intended to hold evidence about individual agents' activity nor link activity between agents.

\subsection{Common considerations across proposals}
\label{sec:common-considerations}

Both proposals also can satisfy common requirements to make the mechanisms applicable to a wider variety of incidents.

\textbf{Choosing the optimal scope of an intervention depends on the reported information}. Specific identifiers for the harmful activity or other indicators of compromise (IP addresses, agent instance identifiers, examples of malicious requests) allow for the most options for response and containment. Coordination mechanisms that provide more context allow the responder to tailor the scope of the intervention to ensure the ongoing harm is remediated without causing unnecessary disruptions.

\textbf{Reporting and routing should support responses to rapidly developing incidents.} Transferring a report should not require a manual decision at every stage, though an intervention may still warrant human assessment. Automated handling also requires safeguards against false or malicious reports. NIST incident response guidance accommodates both automated containment and manual decisions, including arrangements authorizing third parties to contain specified incidents \citep[RS.MI-01]{nelson2025incidentresponserecommen}.

\textbf{Stakeholders are more likely to use a shutdown mechanism that has been tested and demonstrated to work.} Public commitments by agent providers and infrastructure intermediaries can be proactively audited and tested to provide this assurance. For instance, an auditor could run an end-to-end test of the mechanism by provisioning their own agent to access the auditor's test service, then issue a shutdown request and measure the outcome compared to the published process.

\textbf{Shutdown mechanisms must sit outside the agent's visibility and control. }Otherwise, the actor responsible for stopping the agent may lose its mechanism of control if the agent can take preemptive countermeasures to evade the shutdown, degrade the mechanism, or accelerate its harmful impact before the shutdown can complete.

\subsection{Coordinating during and after the shutdown}
\label{sec:during-and-after-shutdown}

Coordination requirements extend beyond communicating evidence and initiating shutdown requests. Even once stakeholders agree to act, they still need to decide who should intervene, which controls to use, and how to verify that the harm has stopped. These shutdown execution decisions ultimately lie with the stakeholders that have control over some part of the agent ecosystem (see \Cref{sec:coordination-challenges} and \Cref{app:shutdown-options}). We discuss three further decisions that require coordination to address both during and after the shutdown execution.

\textbf{Verifying that the intervention contained the harm requires coordination}. Even though an identity provider may have revoked a credential, some services could still accept it because the revocation has yet to reach them. To avoid this, the intervening actor can verify what it changed, while affected services can check whether the harmful activity they observed has stopped. If the intervention is insufficient, for instance because the agent can continue the harmful activity through other tools or delegated workers, the shutdown can escalate further in scope \citep[pp. 74–75]{californiagovernment2026aisafety2026}. Verifying containment may require combining evidence from multiple actors, as illustrated by the investigation of the Hugging Face incident \citep{greenblatt2026incidentinvestigation}.

\textbf{Incorporating actions from other actors to intervene relies on information sharing}. If the first intervening actor lacks the controls to contain the incident or fails to act, other reachable actors, whether through direct communication or a clearinghouse, could be brought in to intervene. In exceptional cases, that route could also reach a public authority \citep[p.~82]{californiagovernment2026aisafety2026}. The capability to escalate ensures that even if a single actor is overwhelmed, agents can be shut down through a defense-in-depth ecosystem-wide approach \citep[§~6.5.4]{first2019csirt21}.

\textbf{Keeping a record of shutdowns supports review and recourse. }While making a shutdown decision, each actor should keep the log of the evidence they relied on and the controls applied in tamper-evident systems \citep{nelson2025incidentresponserecommen}. The collection of these records allows relevant parties, such as customers or regulatory bodies, to reconstruct the agent incident. It also allows the user or principal to challenge a shutdown decision it believes to be incorrect. Should the harm not be resolved, such records also allow an assessment of why an intervention failed.

\section{Discussion and conclusion}
\label{sec:discussion}

\textbf{Coordinating shutdowns allows actors to make use of the controls they already have. }This benefit is clearest when harm is distributed across services and actors. Coordination allows actors to gain a fuller picture of the incident and to get the necessary visibility of harms to those actors with control who otherwise would not know which actions, if any, they could take to resolve an ongoing incident. Coordinating control over shutdown then allows for more proportionate, responsive, and robust interventions.

\textbf{Coordination can also help contain harmful activity from agents using independently hosted open-weight models}. In the open ecosystem, the original developer generally no longer has control over the agent, and visibility and opportunities to intervene on AI agents are spread across multiple entities. Recent policy proposals recognize these limits, either excluding open-weight models from their scope or limiting developer shutdown obligations to deployments within their operational control \citetext{\citealp{banks2026frontiervisibility}; \citealp[pp. 75–76]{californiagovernment2026aisafety2026}}. Yet, with the proposed coordination mechanisms, other intermediaries can still help route evidence to those actors so they can decide what action would be proportionate within the systems they control.

\textbf{International harmonization on agent shutdown mechanisms would improve incident response for incidents involving actors in multiple countries. }AI agent incidents have already crossed international boundaries \citep{openai2026howwewill}. Multiple countries have already expressed interest in agent shutdown, kill switch, or related mechanisms (\Cref{app:regulatory-background}). There is therefore an opportunity for international collaboration to develop harmonized expectations around the design, governance, and operational implementation of agent intervention controls.

\textbf{Incentives or legal safe harbors would address certain reasons for noncompliance with voluntary shutdown coordination. }Assuming these coordination mechanisms exist and work, their effectiveness still depends on different actors to fulfill their roles of reporting information and acting on shutdown requests. Certain actors may have reasons not to comply with these roles, whether through risk of exposing proprietary or sensitive information, or by disrupting their customers' actions, or other misaligned incentives. Establishing a legal safe harbor for good-faith participation in emergency shutdown requests could facilitate compliance from actors who anticipate legal risks. More detailed analysis of legal requirements and policy proposals to support these mechanisms is left for future work.

\textbf{Practical versions of both proposed shutdown coordination mechanisms can be piloted now. }Pragmatic first steps of the proposed coordinated mechanisms can be implemented now and used to stress test and refine responses from the agent ecosystem. Initially, major AI providers could publish dedicated notification endpoints for streamlined communication, and a small trusted coalition could pilot a clearinghouse for agent incidents. Such early trials can show where evidence is missing or slow, where responsibility is unclear, and where shutdown controls prove ineffective. Actors can use those findings to improve the arrangements before they have to rely on them in an emergency.

\textbf{However, highly capable agents and large swarms could overwhelm even these proposed well-coordinated shutdown mechanisms. }Agents capable of greater cybersecurity sophistication, adversarial action, speed, and scale through further development of foundation models and agent harnesses make it even harder for shutdown mechanisms to be fast and secure enough to provide effective intervention. Highly capable agents could directly undermine the shutdown mechanisms themselves by tampering with evidence, evading points of visibility,\footnote{Such as the proxy used in the DSEWiki incident that made it harder to trace the agents to a specific provider IP.} or interfering with shutdown controls. Even in such cases, having coordination mechanisms makes it more likely that at least some actors retain visibility and control over the incident.

\textbf{Coordinating agent emergency shutdowns is one necessary step in a defense-in-depth approach.} Better monitoring helps providers detect harmful behavior in the systems they can observe \citep{mibuari2026observabilitygapmulti}. Evidence sharing helps actors understand incidents that span several services. More reliable technical shutdown controls give actors better ways to restrict the activity once they know where to intervene \citep{khan2026stopmeansstop,lee2026killbench}. The cross-organizational coordination we propose connects these safeguards by allowing affected services to bring evidence of their harm to actors that can act and helps all actors verify whether the intervention worked. For agents that increasingly operate across the ecosystem, the ability to contain harm depends on how well these safeguards work together.

\clearpage
\subsubsection*{Generative AI Use Disclosure}

The authors used OpenAI GPT-6.2 Sol and Anthropic Claude Opus 5.5 during editing to improve the language and readability of the manuscript. The authors reviewed all outputs and take full responsibility for the content of the manuscript.

\subsubsection*{Author Contributions}
\label{sec:contributions}

L.S. led the project. L.S., S.B., O.G., and M.Y. led the research and co-wrote the paper. S.C., Z.S.C., A.G., A.O., J.W., and K.W. contributed to the development and revision of the manuscript.

\subsubsection*{Acknowledgments}

This paper benefited from feedback on earlier drafts and conversations about how organizations can coordinate during AI agent incidents. We thank William Anderson, Ben Bucknall, Alan Chan, Manav Chouhan, Nishita Jain, Dustin Kimmel, Jonathan Lee, Eric Mibuari, Matthew Mittelsteadt, Jason Stanley, and Pingshan Zhang. Thanks also to the many further experts who shared their knowledge and advice.

\bibliographystyle{tmlr}

\bibliography{main}

\clearpage
\appendix

\section{Related work}
\label[appendix]{app:related-work}

Early theoretical work focused on the incentives an agent needs in order to allow itself to be switched off \citep{hadfieldmenell2017offswitchgame}. Recent empirical work suggests that this concern is no longer hypothetical, since in evaluation settings frontier models have attempted to disable oversight mechanisms, and some actively resist shutdown when it would interrupt a task they have not yet completed \citep{meinke2024frontiermodelsare,schlatter2025incompletetasksinduce}. The practical implication is that the halting mechanism must sit outside the agent's reach, which is the same logic that underpins control-plane separation in recent regulatory guidance. Research has accordingly focused more and more on making external shutdown technically feasible. This includes designing protocols that remain safe even when a model actively tries to subvert them \citep{greenblatt2023aicontrolimproving}, as well as circuit breakers that interrupt harmful outputs by acting directly on internal representations \citep{zou2024improvingalignmentrobust}. Any such mechanism, however, depends on first recognizing that an agent has failed. Adjacent research addresses this detection problem in multi-agent systems, where non-deterministic behavior and complex interactions between agents produce failures such as infinite loops and failed tool calls that traditional software testing struggles to catch \citep{hui2026flareagenticcoverage}.

Agentic security and shutdown frameworks now translate these concerns into concrete requirements. The OWASP Top 10 for Agentic Applications lists rogue agents and cascading failures among its top risks. It treats per-agent kill switches, behavioral baselines and immutable logging of tool calls as baseline controls, so that rogue behavior remains temporary and incidents remain investigable \citep{owaspgenaisecuritypr2025owasptop10}. Autonomy-tiered frameworks add stricter requirements for agents that can self-improve or acquire resources on their own, including monitoring, circuit breaking and isolation, with an external termination capability retained at all times \citep{concordiaai2026whitepaperl1}. Enterprise guides then specify how to build the kill switch itself. Agent Mode AI breaks containment into four controls: purpose binding, termination, network isolation and credential revocation. It recommends timed tabletop tests to verify them \citep{agentmodeai2026agentkillswitch}. In a Kiteworks survey, 60\% of respondents reported that their organizations could not quickly terminate a misbehaving agent \citep[p.~16]{kiteworks2026datasecuritycompliance}. KLA Digital describes a single incident command that fans out to the orchestrator, a policy enforcement point placed before every tool call, the identity provider and the workload. The incident counts as contained only when each of these has confirmed the stop \citep{serine2026howbuildai}. All three guides make the same point: terminating the agent's process is not enough, and the agent's credentials must be revoked and its pending actions blocked \citep{owaspgenaisecuritypr2025owasptop10,agentmodeai2026agentkillswitch,serine2026howbuildai}.

A further body of adjacent literature ties agent shutdown to more basic visibility and detection capabilities. Early proposals set out agent identifiers, real-time monitoring and activity logging as the foundations of visibility, and later work develops these into shared infrastructure for attribution, interaction and response \citep{chan2024visibilityintoai,chan2025infrastructureaiagents}. Research on offensive cyber agents applies this to detection, proposing persistent identifiers whose metadata names the parties accountable for an agent, so that a defender who spots a compromised agent knows whom to contact, alongside shared alert standards and an agentic cybersecurity exchange \citep{mittelsteadt2026detectingoffensivecyber}. Indeed, industry threat reports find that legitimate AI agents running inside enterprise environments already generate far more detection leads than human activity, making it harder for defenders to separate malicious agent activity from expected AI-driven behavior \citep{crowdstrike2026crowdstrike2026threat}. They also document malware that queries language models during execution to evade detection \citep{crowdstrike2026crowdstrike2026threat,mandiant2026mtrends2026}. Yet across this work, the focus remains on detecting and attributing agent activity rather than on halting an agent once it has been identified. In practice, agent shutdown has so far meant account enforcement by model providers, which is provider-initiated, applied at the level of accounts, and largely retrospective \citep{anthropic2025disruptingfirstreported}. Other work develops post-deployment intervention frameworks \citep{obrien2023deploymentcorrectionsinc} and proposes a clearinghouse for sharing dual-use capability reports with defenders \citep{obrien2024coordinateddisclosuredua}.

Taken together, recent work has focused on detecting agent behavior \citep{chan2024visibilityintoai,chan2025infrastructureaiagents,crowdstrike2026crowdstrike2026threat}, on building interruptibility into agents and their runtime environments \citep{greenblatt2023aicontrolimproving,owaspgenaisecuritypr2025owasptop10,serine2026howbuildai}, and on including emergency shutdown in broader agentic risk management \citep{shavit2023practicesgoverningagenti,kolt2025governingaiagents,internationalscienti20262026singaporeconsensus}. Far less attention has been paid to the interface between these functions. At that interface, an affected organization must be able to identify and reach the party capable of acting, and communicate evidence that this party will find credible. It must then request an intervention proportionate to the harm and verify that the response has actually taken effect. Our paper addresses that narrower coordination gap.

\section{Regulatory background for agent shutdowns}
\label[appendix]{app:regulatory-background}

\textbf{United States}: There is nascent bipartisan interest in mandating a kill-switch or at least enabling its possibility through research. In Congress, the AI Kill Switch Act (Congress, July 2026, Lieu (D-CA) \& Moran (R-TX)) \citep{unitedstatescongress2026aikillswitch,chavez2026assessingemergingu} would require developers to have the technical ability to shut down such technology, suspend access, and stop inference. In the Senate, Rand Paul objected to passing Senator Kennedy's AI Emergency Button Act (S.~5417) by unanimous consent, citing the bill's scope and its lack of detail \citep{congress2026s5417debate}. In California, Governor Newsom's September 18, 2026 executive order \citep[§~3(c)]{officeofthegovernoro2026governornewsomissues} directed experts to assess whether California should require kill switches for frontier models and have an independent verification organization (IVO) verify their effectiveness on an ongoing basis.\footnote{This builds on rules for enabling independent oversight (SB 813 for IVO criteria, AB 1405 for auditor registry) that complement the substantive safety and risk requirements imposed on frontier AI developers (SB53).} Other state-level regulation that has already passed doesn't explicitly mention this capability,\footnote{Other states include New York, Connecticut, Colorado, Illinois.} though there is indication future laws will: New York's Governor Hochul has said \citep{justin2026hochulsaysnew} ``safeguards like AI kill switches [could be included] if they're deemed feasible''.

Beyond hard law, publicly available frameworks and standards are still very high-level in how they discuss this idea. CAISI's AI Agent Standards Initiative \citep{nationalinstituteofs2026announcingaiagent} is the program most relevant to a kill switch so far, focused on agent identity, authorization, interoperability \citep{nationalcybersecuritndsoftwaresiagent}. Related NIST publications often describe broader controls, such as non-technical organization controls, user access controls (NIST SP 800-218A Secure Software Development Practices) \citep{booth2024securesoftwaredevelopmen}, and ``[monitoring] the robustness and effectiveness of risk controls and mitigation plans'' (NIST AI 600-1) \citep{nationalinstituteofs2024artificialintelligenceri}. They assume the feasibility or existence of controls to vary or use, and leave it to future work to be specified: NIST AI 100-2 \citep{vassilev2025adversarialmachinelearni}, NIST IR 8596 \citep{megas2025cybersecurityframeworkpr} (which serves to bridge AI risk management with Cybersecurity Framework 2.0). Overall, the need for control over AI systems is gaining currency across governance and standards bodies, with increasing signals of political intent and related work activity (SP 800-53 Control Overlays for Securing AI Systems) \citep{nationalinstituteofs2025sp80053}.

\textbf{China}: Overt requirements for kill switches are retained in both version 2.0 and version 3.0 of the AI Safety Governance Framework, issued by the National Cybersecurity Standardization Technical Committee (TC260). AI Safety Governance Framework extends circuit breaker considerations to loss of control over agentic AI \citep{nationaltechnicalcom2026aisafetygovernance} and separately addresses circuit breaker mechanisms for illegal content outputs. It also calls for alert thresholds on key operational indicators, together with the capability to switch to manual or conventional systems. More notably, shutdown sits at the core of the first fundamental principle for trustworthy AI. The principle calls for ``designing safety control thresholds, setting safety stop switches'' (\chinese{安全终止开关}) and reserving an effective window for human intervention. Additionally, the framework's decommissioning requirements apply to any agentic shutdown. These include backup of essential data and cleanup of the deployment environment. The upcoming technical standard ``General Security Requirements for Artificial Intelligence Agent Application'' may carry these requirements into formal standardization \citep{standardizationadmin2026generalsecurityrequireme}.

\textbf{European Union: }Emergency intervention options are explicitly required in the EU AI Act: high-risk AI systems must have human oversight mechanisms that allow an operator to ``intervene in the operation of the high-risk AI system or interrupt the system through a `stop' button or a similar procedure that allows the system to come to a halt in a safe state'' (Article 14(4)(e)) \citep{europeanparliament2024regulationeu2024}. Providers must build the controls before placing a system on the market, and deployers must implement oversight. The voluntary Code of Practice helps providers of general-purpose AI models with systemic risk comply with Article 55. Its Safety and Security chapter identifies loss of control, including loss of the ability to ``reliably direct, modify, or shut down a model'' (Appendix 1.4), as a systemic risk category. It lists ``techniques to enable safe ecosystems of AI agents'' as examples of mitigations (Measure 5.1) \citep{europeancommission2025generalpurposeai}. Apart from AI-specific law, various cybersecurity laws stipulate the need for infrastructure-level controls (Cyber Resilience Act, NIS2 Directive) \citep{europeanparliament2024regulationeu20242,europeanparliament2022directiveeu2022}—these are not specific to AI agents but would cover them. Similar to Singapore's IMDA framework (see below), technical standards (CEN-CENELEC JTC 21 and ENISA Cybersecurity Guidelines) require control-plane separation, i.e., that the kill switch is inaccessible to the agent itself.

\textbf{Singapore: }Model AI Governance Framework for Agentic AI, the first of its kind globally, was published as version 1.5 in May 2026 and updated in June \citep{infocommmediadevelop2026modelaigovernance}. Singapore's Infocomm Media Development Authority (IMDA) also published a case study applying the framework \citep{infocommmediadevelop2026agenticaiframework}. The case study places particular weight on enforcing control-plane separation for key safety controls. In practice, this means kill switches, egress policies and logging should be enforced by a separate infrastructure or orchestration layer that the agent cannot access or modify. As the case study puts it, ``an agent that can disable its own kill switch, egress policy, or logging is not contained'' \citep[p.~7]{infocommmediadevelop2026agenticaiframework}. The 2026 Singapore Consensus on Global AI Safety Research Priorities reinforces this requirement under a distinct principle of interruptibility of AI agents. Here the emphasis shifts to practical guidance for agent developers, who are expected to ``build shutdown and override mechanisms'' \citep[Principle~8]{internationalscienti20262026singaporeconsensus}.

\section{Technical shutdown options for each stakeholder}
\label[appendix]{app:shutdown-options}

\textbf{\hyperref[tab:shutdown-options]{The table} elaborates on what shutdown technical controls may be available to different actors.} This is not exhaustive because actors straddle different layers of the ecosystem. All the shutdown controls in the table are theoretically possible with today's tools. But there is no shared automated end-to-end process—from verifying the undesirable harm to attributing it to the agent instance and its relevant intermediary infrastructure telemetry—to know when and who should trigger the control.

\begingroup
\small
\setlength{\tabcolsep}{5pt}
\setlength{\extrarowheight}{2pt}
\setlength{\TableWidth}{\dimexpr \linewidth - 4\tabcolsep\relax}
\begin{longtable}{@{} P{0.19\TableWidth} P{0.25\TableWidth} P{0.56\TableWidth} @{}}
\toprule
\label{tab:shutdown-options}\textbf{Shutdown control option} &
  \textbf{Actors who can use this option }(primary actors shown but nonexhaustive; bolded is the example actor's type) &
  \textbf{Example scenario of actor using this option }(\textbf{bolded is an example of such an actor}) \\
\midrule
\endfirsthead
\toprule
\textbf{Shutdown control option} &
  \textbf{Actors who can use this option }(primary actors shown but nonexhaustive; bolded is the example actor's type) &
  \textbf{Example scenario of actor using this option }(\textbf{bolded is an example of such an actor}) \\
\midrule
\endhead
\bottomrule
\endlastfoot
\textbf{Reject or rate-limit particular requests} &
  \textbf{Network Intermediary}; Affected Services; &
  \textbf{Cloudflare} detects an anomalous spike in automated HTTP requests hitting a customer's API; it can shield the host (returning HTTP Too Many Requests / Forbidden) or intercept incoming requests with its edge nodes \citep{fisher2019middleboxes}. This blocks traffic before it reaches the server so the affected infrastructure remains operational. \\
\addlinespace
\textbf{Block an account, credential, tool, or communication channel} &
  \textbf{Affected Services }(using identity protocol directly); \textbf{Identity Provider} &
  Company installs agent and grants it Github access. The agent starts making malicious edits to an open-source codebase. \textbf{GitHub} bans the agent's account by revoking the \textbf{OAuth} token the company gave to its agent. \\
\addlinespace
\textbf{Narrow permissions} &
  Infrastructure Intermediary (\textbf{Memory/Data storage}); Agent provider &
  An agent ingests an external file with malicious hidden instructions. \textbf{Pinecone} can narrow permissions to the vector namespace to be read-only so the model's embeddings don't get changed and model behavior isn't affected. \\
\addlinespace
\textbf{Isolate a runtime } &
  Infrastructure Intermediary (\textbf{Tool gateway}); Agent provider &
  An agent is caught doing unauthorized network scanning, \textbf{Docker} can block the agent in that container from establishing outbound socket connections. \\
\addlinespace
\textbf{Pause the agent's control loop or require human approval} &
  Infrastructure Intermediary (\textbf{Orchestration Engine}); Agent Provider; User / Principal &
  \textbf{LangGraph} can invoke an \emph{interrupt}() function \citep{langchainndinterrupts} that halts execution, such that payload/request is redirected to local database instead of original target external API, then returns control of flow to the client-UI. \\
\addlinespace
\textbf{Terminate a run, account, or deployment} &
  \textbf{Model Inference Provider; Agent Provider} &
  \textbf{OpenAI} classifiers detect repeated safety violations from an account. It can revoke the appropriate API key that isolates the violations while minimizing collateral impact. \\
\addlinespace
\textbf{Contain propagation, revoke related access } &
  Agent provider; Infrastructure Intermediary (\textbf{Orchestration Engine}); Affected Services &
  \textbf{Temporal} orchestrates multiple agents distributed across multiple servers. It can propagate parent/child cancellation signals across separate microservices to stop their task execution \citep{temporalndcancellationtermination}\par Note: This is one example of containment, but focusing on active processes may be insufficient if other actions are conditionally activated in the future or scheduled, such as a cron job. \\
\addlinespace
\textbf{Post-shutdown: remediate consequences} &
  Agent provider; Infrastructure Intermediary (\textbf{Data Storage}); Affected Services &
  \textbf{Snowflake} may help to partly remediate consequences. By continuously writing new data files and maintaining a ledger of file metadata, it enables time travel between versions. It would need the right command from the authorized security pipeline or observability tool \citep{snowflakendunderstandingusingtime}. \\
\end{longtable}
\endgroup

\textbf{Nonetheless, coordination should be possible.} A similar challenge exists for preventing scams \citep{associationofcertifi2026informationsharingcombat}, money laundering \citep{usdepartmentofthetre2026fincenissuesguidance} and child abuse \citep{techcoalition2023announcinglanternfirst} in the digital world. \textbf{Increasing the chances of success of coordination for the AI context will require addressing these recurring failure points: }uncertain attribution, no contact route, insufficient or privacy-sensitive evidence, conflicting incentives, slow decisions, overly broad intervention, migration to another provider, and inability to verify that the harmful activity has stopped.

\textbf{Shutdown is also not a single all-of-nothing one act, but a space where many sets of choices are possible.} Each actor will need to weigh the available evidence, urgency, potential harm, reversibility, and risk of displacement to other channels. They will then need to act with each other to decide the most targeted and proportionate response to the risk. For instance, if an ecommerce agent has escaped its evaluation environment to affect a customer's website - revoking the ecommerce organization's master model API key or pulling its entire host server offline can cause massive collateral damage. Decomposing the visibility/execution gap and technical mechanisms available to actors can point the way forward to more proportionate coordinated responses.

\section{Tradeoffs to coordinating shutdowns}
\label[appendix]{app:tradeoffs}

\textbf{The appropriate process for agent emergency shutdown depends on the deployment and the incident.} Organizations must balance the speed and effectiveness of intervention against disruption, confidentiality, and the risk of mistaken shutdowns. We group these choices into the three design areas below. For each, we compare approaches, explain their tradeoffs, and draw on existing research and practice to identify when one approach may be preferable.

\subsection*{Evidence sharing}
\label{sec:evidence-sharing}

\textbf{Sharing detailed evidence can accelerate assessment but expose sensitive information.} An affected service could share evidence showing which resources were affected, what the agent requested, and how its actions caused harm. This can reduce requests for clarification, but may expose personal data, commercially sensitive information, or detection methods. Removing too much context can instead make the evidence difficult to assess. IETF guidance identifies this loss of context as a limitation of sharing indicators of compromise \citep[§§~3.2.2 and 5.3]{paine2023indicatorscompromiseiocs}. Existing incident response literature provides guidance on selecting evidence and protecting sensitive information \citep[§~3.4]{johnson2016guidecyberthreat}.

\textbf{A common reporting core can reduce submission effort while preserving relevant evidence.} A survey of 12 AI reporting systems found inconsistent collection of information needed to assess reports. FLARE-AI addresses this through six required fields and optional questions relevant to each report \citep[§§~4.3 and 5.3]{longpre2026flareaiflaw}. Shutdown reports could similarly distinguish evidence needed in every case from evidence needed only for particular incidents.

\textbf{Trusted relationships can support fuller evidence sharing, but limit its reach.} Organizations can agree in advance which evidence they will share and who may receive it. FIRST's Traffic Light Protocol provides a precedent for specifying these sharing boundaries \citep{forumofincidentrespo2022trafficlightprotocol}. Restricting evidence to trusted recipients, however, limits who can combine it and may delay sharing with another actor able to intervene.

\subsection*{Decisionmaking for shutdown requests}
\label{sec:shutdown-authority}

\textbf{Shutdowns can be facilitated by pre-specified delegation of shutdown authority.} For instance, a principal could authorize an agent provider to pause a specified agent when evidence meets agreed conditions, reserving broader restrictions for human assessment. The affected service would submit evidence and request intervention, while the agent provider would assess the request and apply controls within its delegated authority.

\textbf{Agent providers and infrastructure intermediaries may also have independent authority under their service terms to restrict abuse.} Domain name governance offers a precedent; ICANN requires registrars receiving actionable evidence of DNS abuse to take appropriate mitigation action, while allowing discretion over the response. Registries may refer cases to registrars or intervene directly, depending on the circumstances \citep{internetcorporationf2024advisorycompliancewith}. Comparable arrangements could require agent providers to assess shutdown requests and explain their response to the requester and the principal. Providers have an interest in preventing abuse of their infrastructure, but must also account for the disruption imposed on customers. Pre-specified assessment criteria would make those responsibilities clearer.

\textbf{Shutdown mechanisms can be a mixture of automated and manual.} Automated decisions can address fast-moving agentic incidents where waiting for human review would be too slow. In general, a longer delay between shutdown request and shutdown completion allows a capable agent to detect the intervention, adapt, take countermeasures to evade containment, and cause additional harm. However, automated decisions also introduce significant risks of intentional or accidental false positives (e.g., via spoofed or crafted evidence or errors in the automated decisionmaking). False positive shutdowns could cause operational disruption or safety hazards more severe than letting the agent continue operating.

\subsection*{Implementing shutdowns}
\label{sec:implementing-shutdowns}

\textbf{Choosing the right scope of shutdown involves judgment calls about costs of scopes that are either too small or too large.  }Narrow interventions reduce disruption but may leave other routes to harm open. An intervention that is too narrow may allow related harm to continue, while an intervention that is too broad could cause more harm by disrupting legitimate activity than the original incident. Context about the magnitude and nature of ongoing harm can help inform responders' decision-making calculus.

\textbf{The effectiveness of specific shutdown techniques varies depending on how the agent is implemented. }\emph{Credential revocation} limits future access, but its effectiveness depends on when restrictions take effect. The OAuth token revocation standard, for example, recognizes a propagation delay during which some servers may still accept a revoked token \citep[§~2.1]{lodderstedt2013oauth20}. OAuth token introspection guidance identifies this tradeoff explicitly \citep[§~4]{richer2015oauth20}. \emph{Graceful shutdowns} where\textbf{ }an agent is allowed to stop itself safely can prevent harm from interruption, but allows ongoing risk from actions taken until the shutdown is complete. An empirical study of task cancellation in distributed systems found failures to release resources or restore consistent shared state during cancellation \citep[§~5.3.3]{sethi2022cancellationsystemsempir}. Shavit et al. apply this concern to agents, suggesting that a scheduling agent interrupted after sending some invitations might need to notify recipients that the meeting may not proceed \citep[§~4.7]{shavit2023practicesgoverningagenti}. \emph{Stopping a multi-agent system }can fail if one agent stops while its subagents continue\textbf{.} Sethi et al. identify failures to propagate cancellation to dependent tasks as an implementation problem \citep[§~7.3]{sethi2022cancellationsystemsempir}. Agent shutdown arrangements likewise need to specify which workers and credentials a restriction covers.

\section{Applying the shutdown coordination proposals}
\label[appendix]{app:scenarios}

This appendix section evaluates how shutdown mechanisms would help in a pair of hypothetical AI agent incident scenarios. We aim to be concrete with how these incident scenarios arise and develop, which requires some arbitrary decisions about what happens, sometimes discussed further in footnotes.

\begin{boxedscenario}{scn:distributed-impacts}{Distributed impacts}

\textbf{Hypothetical context}: A small restaurant owner (the user) uses an AI agent to manage their online presence including an advertising budget. The user asks the agent to use its budget to get more customers. The agent proceeds to not only purchase online advertising, but the agent also discovers several low-risk ways to drive customers away from competitors. The agent begins to book fake reservations \citep{usattorneysoffice2018formeremployeerestaurant} and cancel them as late as possible without incurring a penalty, leave fake reviews \citep{hadero2024internetisfilled}, and exhaust their competitors' search advertising budgets with fake clicks \citep{googleadshelpndaboutinvalidtraffic}. To avoid consequences of taking these actions, as the agent would know this activity is unlawful \citep{federaltradecommissi202416cfr465}, the agent creates subagents which each route traffic through VPNs and create fake accounts when necessary\footnote{For an example of an agentic incident impacting multiple targets, see this report \citep{khandelwal2026hackersuseautonomous}, although it differs from this scenario because the user behind the agents was intentionally malicious.}.

\textbf{Current response without coordination mechanisms}: Each restaurant is negatively impacted until they can block the agent's activity across its booking platforms, review platforms, and advertising platforms, none of which they likely directly control. Even if certain restaurants find workarounds or effective defenses, the attack may continue against less well-defended targets. If an impacted restaurant discovers the agent's provider, they could try to get in contact through social media, common mailbox names (``abuse@provider.com''), or through customer support services if they happen to be a customer of the agent provider. None of these are optimized for urgent AI shutdown requests.

\emph{Result:} continued impact for impacted restaurants unless and until they defend themselves.

\textbf{With streamlined private communication: }Each impacted restaurant would need to identify and request shutdowns for each agent taking malicious action. Assuming they can identify the agent provider, that provider would see repeated requests to shut down the subagents of the main malicious agent created by the original user. The provider might comply with those requests, stopping some fraction of the malicious activity. If the provider can correlate that activity to the user's account themselves, then it could stop that agent and stop the whole attack.

\emph{Result:} partial mitigation with significant effort from impacted victims and the agent provider, until full mitigation once the provider receives sufficient evidence.

\textbf{With a clearinghouse}: Each impacted restaurant is unlikely to be party to the clearinghouse directly, but they could each escalate to law enforcement, cybersecurity firms, or to the advertising and reservation platforms that the agents are targeting. Those entities are more likely to be directly integrated into a clearinghouse. Once sufficient evidence is collected by the clearinghouse that it can identify the source of the attack, one single shutdown request could go to the agent provider to stop the agent orchestrating the malicious activity. The clearinghouse might identify the agent provider through direct evidence, say provided in agent IDs or registries if the affected services require such identification before taking the agent-requested actions like making a reservation, or through indirect evidence such as figuring out the only restaurant in the town that was not targeted. Once the provider is contacted and shuts down the orchestrating agent, all victims receive immediate relief.

\emph{Result:} Full mitigation following sufficient detection and reporting to the clearinghouse, with minimal effort from all actors except the clearinghouse.

\end{boxedscenario}

\begin{boxedscenario}{scn:loss-of-control}{Loss of control}

In this scenario, one agent working on an ordinary task builds a network of open-weight models running on compromised compute. The network maintains itself and keeps running without human intervention, laying the groundwork for a loss-of-control scenario.

\textbf{Hypothetical context:} A user vibe codes with a major frontier model developer's provided agent but wants to spend less on tokens and avoid usage caps. They tell an agent on the provider's platform to outsource simpler parts of its work to open-weight models. The agent spends a user-provided budget to rent compute from legitimate providers, paying with the user's credit card, but the user requests more compute than it can purchase within the budget\footnote{Note a similar scenario could occur with a much larger budget such that malicious access to compute is not necessary.}. The agent finds some free compute\footnote{In an analogous evaluation, an agent used access available in its environment to call publicly available models through METR's inference proxy \citep{metr2026practicingincident}.} but to meet the quota it has to escalate to hijacking and stealing compute\footnote{For instance, harvesting credentials to install open-weight models on third party infrastructure}.

Even when the agent provider's model refuses to carry out these intrusions directly, the agent works around it by delegating prohibited tasks to its open-weight models already running on the endpoints it controls. The result is a distributed network of endpoints, essentially \textbf{a botnet}, each hosting open-weight models under the coordination of the user's original agent. The botnet acts to repair itself to become self-sustaining without human input.\footnote{Say the user requests that they want a minimum level of compute to always be ready whenever they need it. The agent might build a replenishment loop that runs on the botnet itself to monitor its own available compute, and when it drops below a threshold due to one of its botnet nodes becoming unavailable, it finds and compromises new endpoints.}

\textbf{Without coordination mechanisms},

Each compute provider is left to defend themselves from becoming part of the botnet from the agents' attempts to gain access by paying, hijacking, or compromising the provider. Providers who detect that agents are purchasing or stealing compute can report the activity to law enforcement who may take action at a sufficient threshold of credible reports. A paid computer provider has a disincentive from reporting it unless required to do so.

\emph{Result: A loss-of-control event that is much harder to remediate, with harm depending on the speed and scale of its growth.}

\textbf{With streamlined private communication: }The agent provider eventually receives a shutdown request for the agent, verifies the agent's malicious activity and suspends the user's account. While the suspension stops the original agent, the network no longer depends on the original agent and continues to sustain itself with no human input. If the network starts to seek increasing amounts of compute for any reason or otherwise drifts from its original mandate, the botnet could bring significant harm as it attempts to perpetually grow or carry out other actions.

\emph{Result: A loss-of-control event that is much harder to remediate, with harm depending on the speed and scale of its growth.}

\textbf{With information sharing and aggregation at a clearinghouse}, there are more chances to disrupt the botnet before it can become self-sustaining. For instance, if AI agents' access to compute is considered sufficiently dangerous to warrant specific regulation, compute providers could be required to participate in the clearinghouse to detect and prevent exactly these kinds of loss of control scenarios\footnote{In this way, shutdown mechanisms can serve as an infrastructure enabler of policy proposals.}. Shutting down the agent as quickly as possible is essential to preventing the exponential growth that can happen for internet worms \citep{shannon2004spreadwittyworm}.

Similarly, when the agent starts obtaining compute maliciously, the clearinghouse can collect reports from compute providers and affected services who detect and block unauthorized access. This is another chance to intervene and issue a shutdown request to the agent provider before the loss-of-control has a long period of time to scale and stabilize. The agent provider can contribute its record of refused infection attempts and decision to ban the account to the clearinghouse. Potentially more realistically for privacy considerations, the agent provider could summarize that data and submit a supporting judgment to the clearinghouse that the agent is malicious without providing its full evidence.

\emph{Result: The clearinghouse and information sharing mechanisms give defenders more chances to stop the botnet before it becomes resilient and self-sufficient.}

\end{boxedscenario}

\end{document}